\documentclass[11pt,a4paper]{article}
\usepackage[margin=2.5cm]{geometry}
\usepackage[T1]{fontenc}
\usepackage{hyperref}
\usepackage{listings}
\usepackage{microtype}
\usepackage{xcolor}
\usepackage{graphicx}
\usepackage{todonotes}
\usepackage{cite}

\usepackage{fancyhdr}
\fancypagestyle{firstpage}{
  \fancyhf{}
  
  \fancyhead[R]{OPENMAPP-26-007, IPPP/26/96}  
  \fancyfoot[C]{\thepage}
}

\usepackage{xspace}
\newcommand{\inspire}{\textsc{Inspire}\xspace}
\newcommand{\hepdata}{\textsc{HEPData}\xspace}
\newcommand{\arxiv}{arXiv\xspace}

\title{OpenMAPP Analysis Summary: a unified overview of analysis coverage in LHC reinterpretation tools}

\author{Andy~Buckley\textsuperscript{1}, 
Martin~Habedank\textsuperscript{1,2},
Sabine~Kraml\textsuperscript{3},\\
Arpita~Mondal\textsuperscript{3}, 
and Graeme~Watt\textsuperscript{4}\\[0.8em]
\small 
\textsuperscript{1}School of Physics \& Astronomy, University of Glasgow, G12 8QQ, Glasgow, UK\\
\small \textsuperscript{2}International Center of Elementary Particle Physics (ICEPP), The University of Tokyo,\\
\small 7-3-1 Hongo, Bunkyo-ku, Tokyo 113-0033, Japan\\
\small \textsuperscript{3}Laboratoire de Physique Subatomique et de Cosmologie (LPSC),  Universit\'e Grenoble Alpes,\\ \small CNRS/IN2P3, F-38026 Grenoble, France\\
\small \textsuperscript{4}Institute for Particle Physics Phenomenology (IPPP), Durham University, Durham, DH1 3LE, UK}
\date{}

\begin{document}

\maketitle
\thispagestyle{firstpage}

\begin{abstract}
We present the OpenMAPP Analysis Summary, a tool for identifying the experimental analyses implemented in particle-physics reinterpretation frameworks. It aggregates the analysis lists published by the individual frameworks into a common database, supplemented with bibliographic metadata from \inspire. It also identifies analyses for which statistical models have been published. The database is accessible through an interactive web interface and a standalone command-line tool, providing complementary means of exploring, comparing, and programmatically querying the analysis coverage of different reinterpretation frameworks and the availability of statistical models. This addresses a long-standing request of the reinterpretation community and contributes to making existing reinterpretation resources more easily discoverable and reusable.\end{abstract}

\section{Introduction}
Reinterpretation of experimental results in terms of alternative theoretical models is an integral part of the physics programme of the Large Hadron Collider (LHC).
Over the past decade, considerable progress has been made in the public provision of information necessary for reinterpretation, as well as in the development of public software frameworks that exploit this information~\cite{LHCReinterpretationForum:2020xtr,Bailey:2022tdz,LHCReinterpretationForum:2025zgq}. A large number of experimental searches and measurements have consequently been implemented in such frameworks, considerably extending their physics reach beyond the interpretations provided in the original experimental publications. 
The publication of full statistical models by the experiments further enhances the fidelity of reinterpretations~\cite{Cranmer:2021urp}.


The available reinterpretation tools employ different methodological approaches and have complementary areas of applicability. Their analysis coverage varies according to their respective physics focus, technical capabilities, and available development resources. Moreover, the same experimental analysis may be implemented in several tools, sometimes exploiting different types of information provided by the experiments. Identifying the available implementations is thus an important preliminary step in planning a phenomenological study or extending the capabilities of an existing reinterpretation framework. In addition, the experiments increasingly publish the full statistical models of their analyses; 
knowing whether a statistical model is publicly available for a given analysis is therefore as relevant as knowing which tools implement it.

While the individual tools generally provide lists of the analyses they implement, obtaining an overview across the different frameworks has remained cumbersome. Users typically need to consult several databases, repositories, or documentation pages, which differ in their structure, naming conventions, and level of detail. A central, searchable, and automatically updated overview of the analyses implemented in public reinterpretation tools has therefore been a long-standing request of the LHC reinterpretation community. Such a resource is of interest not only to phenomenologists performing reinterpretation studies, but also to tool developers seeking to identify gaps in analysis coverage, avoid unnecessary duplication of effort, and facilitate cross-validation between independent implementations.

These considerations motivate efforts to improve the discoverability and interoperability of existing reinterpretation resources without imposing a common software framework. In this contribution, we present the OpenMAPP Analysis Summary~\cite{AnalysisSummary}, which brings together the analysis inventories of different tools and information on the availability of statistical models in a machine-readable database accessible through a web interface and a command-line tool. 
Section~\ref{sec:DatabaseConstruction} describes the data sources and the construction of the database. Sections~\ref{sec:web-interface} and \ref{sec:standalone-tool} present the web interface and the command-line tool, respectively. Section ~\ref{sec:conclusion} provides conclusions and an outlook, while Appendices~\ref{app:analyses-declaration-schema} and \ref{app:combined-schema} document the JSON schemas used. 

\section{Data sources and construction of the combined database}
\label{sec:DatabaseConstruction}
The basis of the OpenMAPP Analysis Summary is the provision of machine-readable analysis lists by the individual reinterpretation tools. 
A common JSON schema for declaring analysis implementations has been developed within the OpenMAPP project~\cite{OpenMAPP} for this purpose, with version 1.0.0 of the schema available in the \hepdata software repository~\cite{DeclarationSchema}. 
It supersedes the simpler schema (version 0.1.0)~\cite{LegacySchema}, which has been used since 2016~\cite{Maguire:2017ypu} to link Rivet~\cite{Buckley:2010ar} analyses and was subsequently adopted by other tools.
This schema, detailed in Appendix~\ref{app:analyses-declaration-schema}, provides a common format for the analysis inventories published by the individual tools. 

At the time of writing, \texttt{analyses.json} files are provided by  
Rivet~\cite{Buckley:2010ar,Bierlich:2019rhm}, Contur~\cite{Butterworth:2016sqg,CONTUR:2021qmv,CONTUR:2025yis}, SModelS~\cite{Kraml:2013mwa,Ambrogi:2017neo,Ambrogi:2018ujg,Alguero:2021dig,Altakach:2023bdn,Altakach:2024jwk}, CheckMATE~\cite{Drees:2013wra,Dercks:2016npn}, MadAnalysis~5~\cite{Conte:2012fm,Dumont:2014tja},  HackAnalysis~\cite{Goodsell:2024aig}, CMS Combine~\cite{CMS:2024onh}, GAMBIT~\cite{GAMBIT:2017qxg,GAMBIT:2017yxo,GAMBIT:2025qto}, SimpleAnalysis~\cite{ATL-PHYS-PUB-2022-017} and the Analysis Description Language (ADL)~\cite{Prosper:2022lnf} repository.  
\hepdata uses these files to display badges linking to tool implementations in analysis records and to make the implementations searchable. 
For example, the query \texttt{analysis:SModelS} returns the \hepdata records for analyses implemented in SModelS. 

Statistical models directly uploaded by the experiments to \hepdata are also assigned badges in the analyses records, and they can be queried through the \hepdata search interface in the same way as the tools implementations. This concerns in particular JSON-serialized statistical models in HistFactory~\cite{Cranmer:2012sba,Heinrich:2021gyp} and HS3~\cite{Burgard:2026yao} formats.\footnote{A
new \emph{Visualise} button on \hepdata imports HistFactory (and soon HS3) files into WorkspaceExplorer~\cite{WorkspaceExplorer}.}
Thus a search for, e.g., \texttt{analysis:SModelS AND analysis:HistFactory} returns the \hepdata records for analyses implemented in SModelS for which a HistFactory likelihood is available. For details, see~\cite{HEPDataAnalyses} and the `Advanced Search Tips' on \hepdata.

A combined database could hence in principle be constructed from the \hepdata records. However, implementations listed by the tools are linked in \hepdata only if the corresponding publications have \hepdata records. Moreover, \hepdata retains only the links to the implementations, not the additional information provided by the tools, such as links to validation material. These limitations motivate the construction of a separate database by the OpenMAPP Analysis Summary.

The OpenMAPP Analysis Summary retrieves the analysis lists directly from the relevant tools, thereby including analyses without a \hepdata record and preserving all the information provided by the tools. 
The combined database follows a separate analyses summary JSON schema, described below and in more detail in Appendix~\ref{app:combined-schema}, which accommodates information from multiple tools together with bibliographic metadata.

The list of participating tools and the URLs of their JSON files are obtained from \hepdata through a dedicated endpoint URL~\cite{HEPDataEndpoints}. 
In addition to the statistical models provided through the CMS Combine system, which is indexed by \hepdata as an external tool,  HistFactory~\cite{Cranmer:2012sba,Heinrich:2021gyp} and HS3~\cite{Burgard:2026yao} likelihoods uploaded by the experiments to \hepdata are retrieved using the queries \texttt{analysis:HistFactory} and \texttt{analysis:HS3}.
Links to the individual likelihood files are included in the database.
In the combined database, each source is labelled either as a tool or as a statistical model. 

The individual JSON files are retrieved and their contents merged using the \inspire~\cite{INSPIRE} record identifier as a common key. This avoids ambiguities arising from tool-specific analysis naming conventions. Bibliographic metadata, including the \arxiv identifier, title, collaboration, publication year, report numbers, and DOIs, are retrieved from \inspire. The experimental analysis identifiers (e.g.\ ATLAS-SUSY-2018-31) are extracted from the links to the collaborations’ public result pages recorded in \inspire or, in the absence of such links, from the comments field of the corresponding \arxiv~\cite{arXiv} record.

The resulting database, \texttt{analyses\_summary.json}~\cite{CombinedDatabase}, follows a dedicated JSON schema~\cite{CombinedSchema}, which distinguishes three levels of information:
\begin{itemize}
\item \textbf{Database level:} schema version, creation date, provenance, and retrieval status of the individual data sources.
\item \textbf{Analysis level:} 
\inspire identifier, associated bibliographic metadata, and, where available, the experimental analysis identifier.
\item \textbf{Implementation level:} source-specific information, implementation identifiers, links to the implementations or statistical models, and, where provided, links to validation material.
\end{itemize}
An important aspect of this structure is the distinction between an analysis, identified with an experimental publication, and its individual implementations. A given publication may have several implementations within the same tool. In SModelS, for example, upper-limit and efficiency-map results may constitute separate entries. Other tools may provide separate implementations for different channels or subsets of signal regions. The hierarchical structure of the combined database preserves this information without duplicating the publication-level metadata. The field names and an example are given in Appendix~\ref{app:combined-schema}.

\begin{figure}[!tb]
  \centering
  \includegraphics[width=\textwidth]{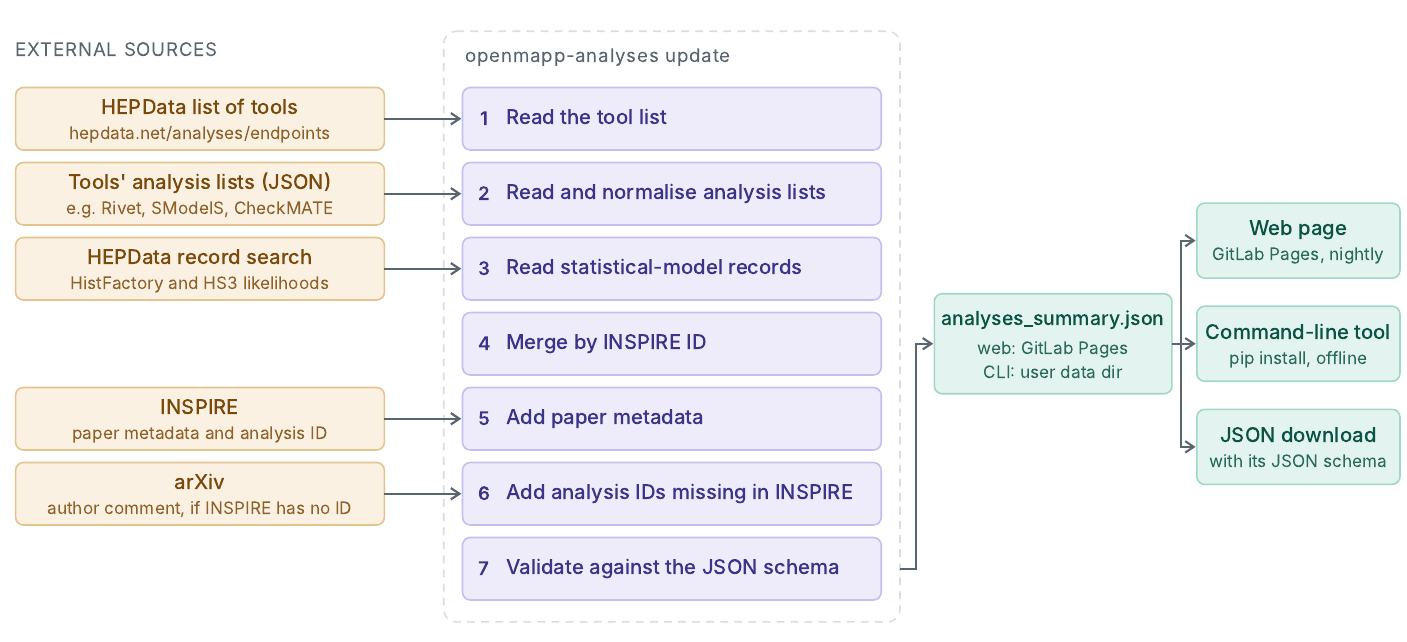}
\caption{Workflow of the OpenMAPP Analysis Summary, from the external data sources to the combined database and its different means of access.}
  \label{fig:workflow}
\end{figure}

The database construction supports both the analyses JSON schema~\cite{DeclarationSchema} as described in Appendix~\ref{app:analyses-declaration-schema} and the older  format~\cite{LegacySchema} still used by some tools. The combined database is validated against its JSON schema~\cite{CombinedSchema} before being saved. To ensure continuity in the event of temporary unavailability of individual data sources, information from previous updates is retained where possible, with the retrieval status recorded in the combined database. The workflow is summarised in Fig.~\ref{fig:workflow}.

The completeness of the database is limited by its sources. 
An analysis appears in the database only if it is listed by at least one of the tools or has an associated statistical model indexed by the database. The completeness, accuracy, and timeliness of the information therefore depend on the underlying sources.
Since the \inspire identifier is the common key, a preliminary result (e.g.\ a conference note) and the corresponding journal publication have different \inspire identifiers and therefore appear as separate entries.
Note that, in contrast to the list of tool implementations, which can comprise analyses without a \hepdata entry, HistFactory and HS3 likelihoods are only found for analyses \emph{with} a \hepdata record.

\section{Web interface}
\label{sec:web-interface}
The most direct way of accessing the OpenMAPP Analysis Summary is through its web interface:
\begin{center}
\url{https://openmapp.gitlab.io/analysis-summary/}.
\end{center}

\noindent
The webpage provides an interactive exploration of the combined database without requiring any local software installation. It is regenerated every night through a scheduled GitLab continuous-integration pipeline, incorporating updates to the analysis lists of the participating tools, the statistical models in \hepdata and the \inspire metadata.
\begin{figure}[!tb]
  \centering
  \includegraphics[width=\textwidth]{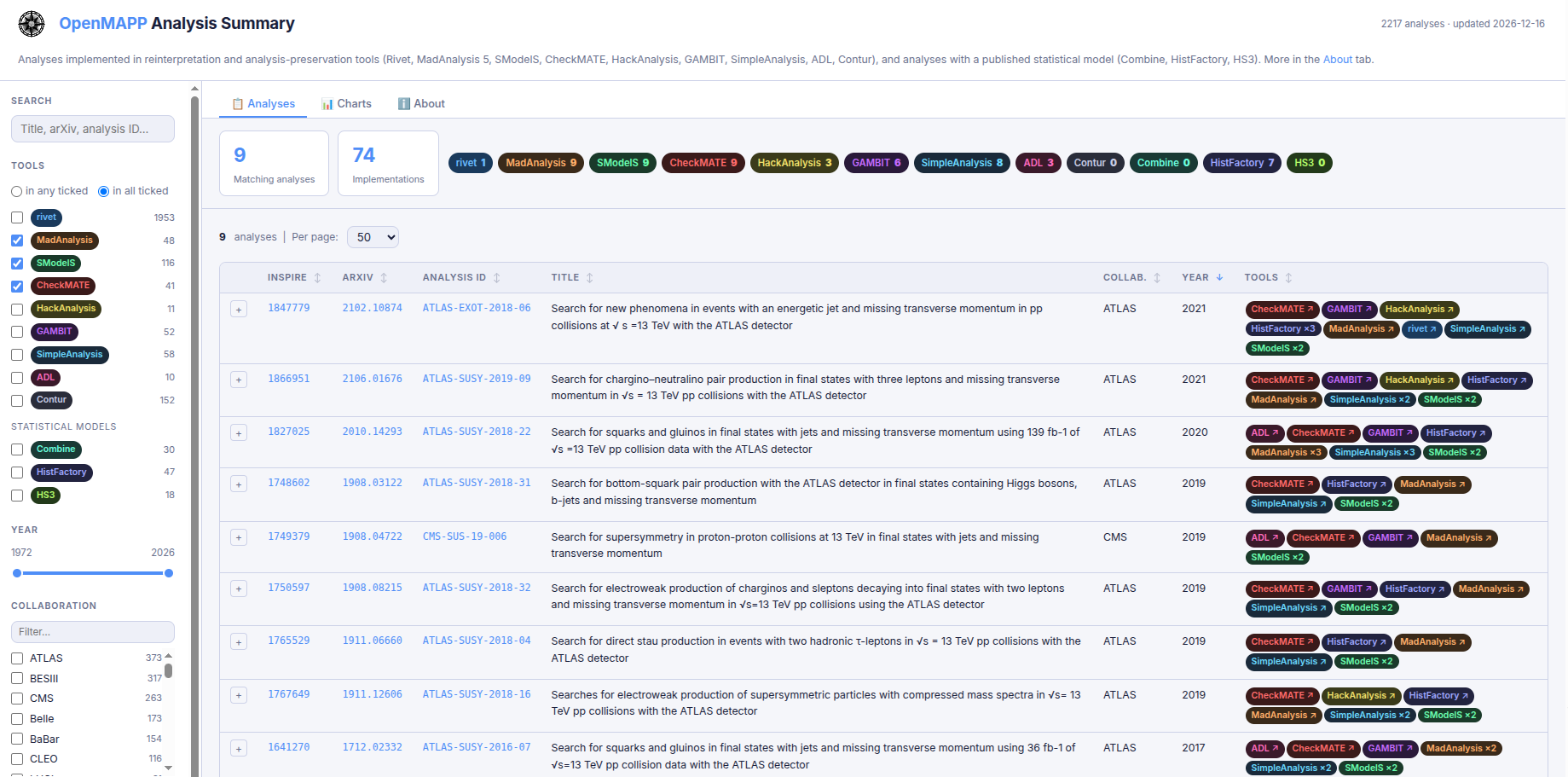}
  \caption{The \textbf{Analyses} tab of the web interface, filtered to show the nine analyses implemented in the three selected tools:: MadAnalysis~5, SModelS and CheckMATE (9 analyses). The Tools column links to the implementations in each tool.}
  \label{fig:webpage-table}
\end{figure}
%
The interface is organised into three tabs: \textbf{Analyses}, \textbf{Charts} and \textbf{About}. 

\begin{figure}[!tb]
  \centering
  \includegraphics[width=\textwidth]{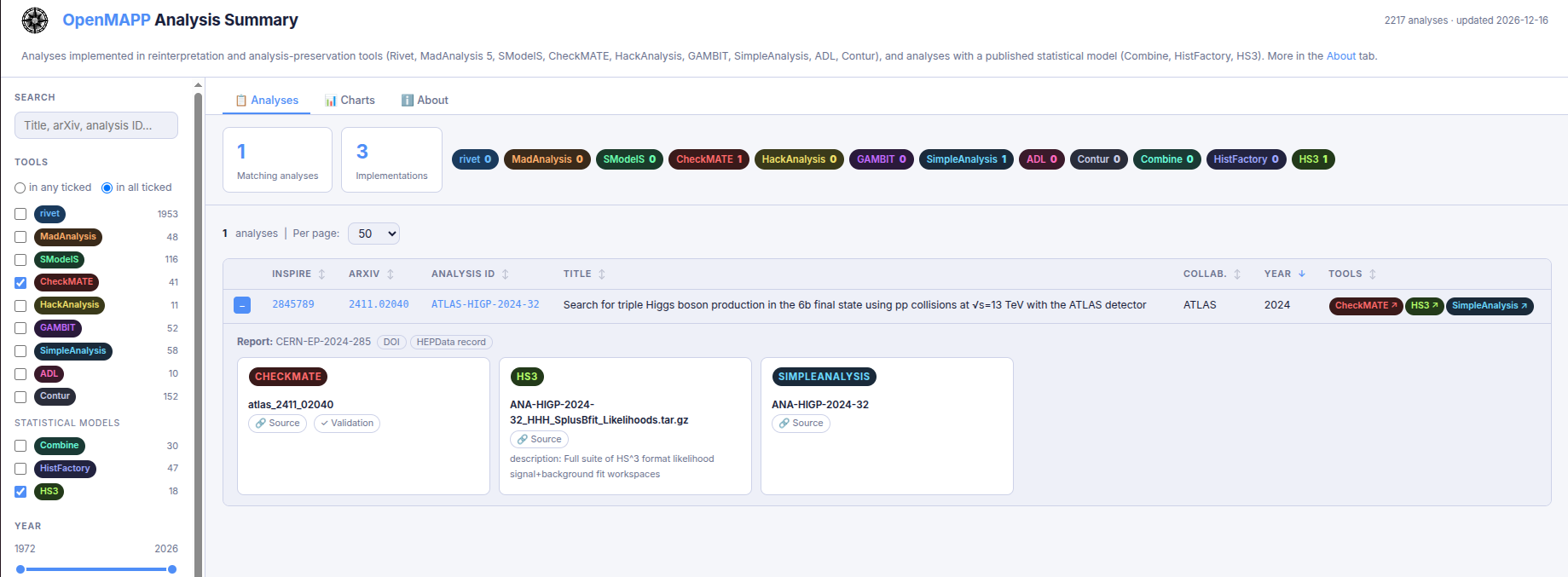}
  \caption{An expanded row of the \textbf{Analyses} tab of the web interface, here for an analysis implemented in CheckMATE for which an HS3 statistical model is available. 
  }
  \label{fig:webpage-plus-tab}
\end{figure}

The \textbf{Analyses} tab presents the information in a sortable table, with one row per experimental publication. The columns display the \inspire and \arxiv identifiers, the experimental analysis identifier, the publication title, the experimental collaboration, the year and the tools in which the analysis is implemented. Each tool name links directly to its implementation or, if there are several, to the list of implementations. An example is shown in Fig.~\ref{fig:webpage-table}. Clicking the ``+'' button of a row expands it to show the report numbers, the DOI and a link to the \hepdata record, together with one card per implementation giving its name, a link to its source and, where provided, a link to its validation material as shown in Fig.~\ref{fig:webpage-plus-tab}.

The search functionality supports queries based on bibliographic and analysis-specific identifiers, keywords in publication titles, and the names of individual implementations. The results can be filtered by tool and/or statistical-model availability, requiring an analysis to match any or all of the selected entries. Additional filters allow selections by publication year range and experimental collaboration. 
The search criteria are retained in the URL, allowing specific queries to be bookmarked or shared.

\begin{figure}[!tb]
  \centering
  \includegraphics[width=\textwidth]{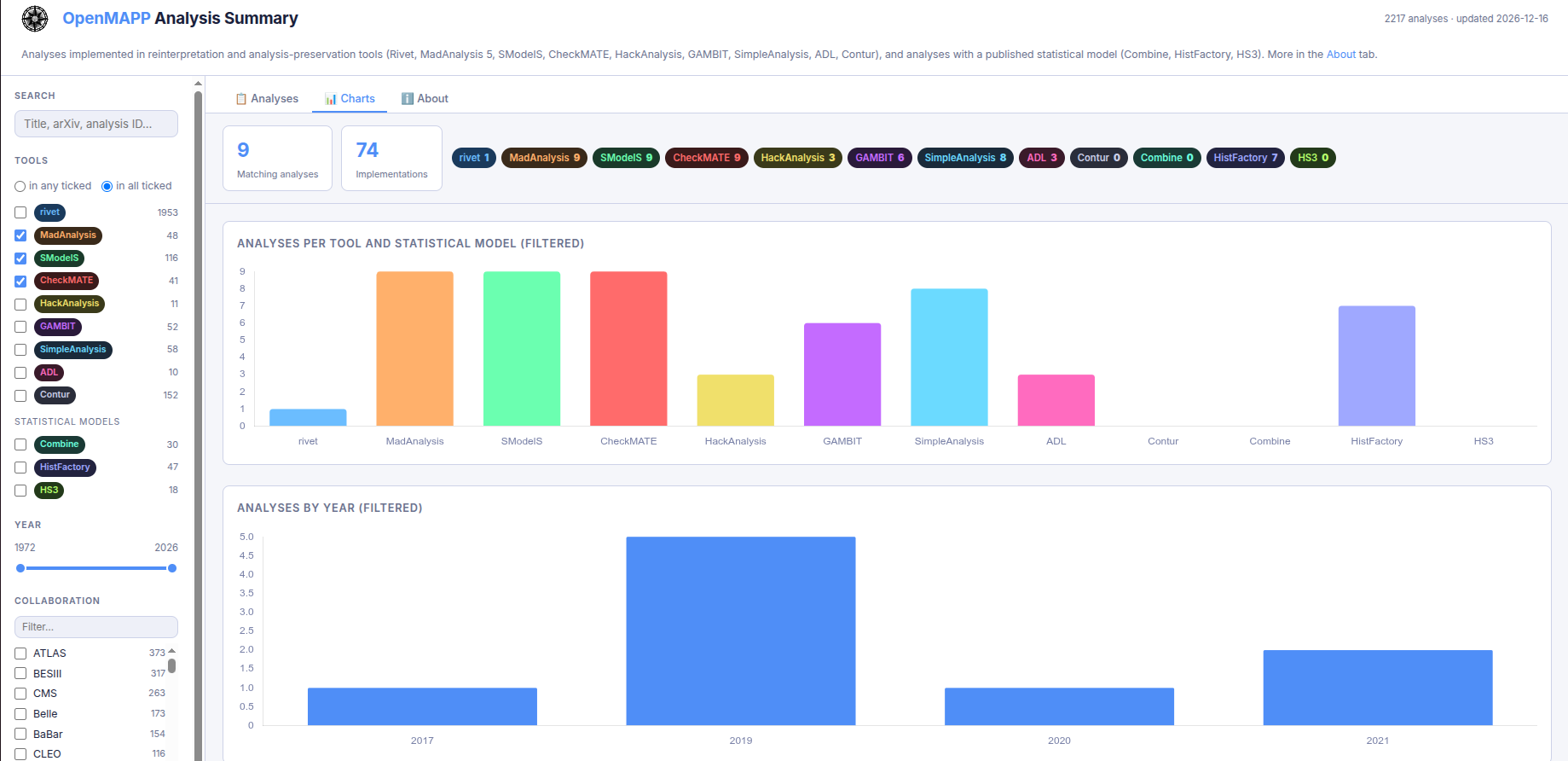}
  \caption{The \textbf{Charts} tab of the web interface for the same selection as in Fig.~\ref{fig:webpage-table}, showing the number of analyses per tool and statistical-model format and their distribution by publication year.}
  \label{fig:webpage-charts}
\end{figure}

The \textbf{Charts} tab provides a graphical overview of the analysis coverage, showing the number of analyses per tool and statistical model, their distribution over publication years and their breakdown by experimental collaboration. These distributions reflect the currently applied filters, making it possible to explore specific subsets of the database. Two of these charts are shown in Fig.~\ref{fig:webpage-charts}.

The \textbf{About} tab documents the origin and organisation of the information presented on the webpage. The complete combined database, \texttt{analyses\_summary.json}~\cite{CombinedDatabase}, and its JSON schema, \texttt{analyses\_summary\_schema.json}~\cite{CombinedSchema}, are also available for download, facilitating the use of the collected information independently of the web interface.

It should be emphasised that the displayed analysis coverage reflects the information provided by the tools themselves. The presence of an analysis in several tools does not necessarily imply equivalent physics coverage or phenomenological applicability of the corresponding implementations.

\section{Standalone command-line tool}
\label{sec:standalone-tool}
For more targeted queries and integration into automated workflows, the OpenMAPP Analysis Summary is also available as a standalone Python package on PyPI~\cite{pypi-openmapp}, providing the \texttt{openmapp-analyses} command-line interface. It uses the same database construction procedure as the web interface and requires Python 3.8 or later.

\subsection{Installation and database initialisation}
\label{subsec:install-database}
The package can be installed with \texttt{pip}:
\begin{lstlisting}
> pip install openmapp-analyses
\end{lstlisting}
Each new release is automatically published to PyPI by the GitLab continuous-integration pipeline.  
Following installation, the local database is constructed by executing
\begin{lstlisting}
> openmapp-analyses update
\end{lstlisting}
This retrieves the input files and the associated bibliographic information as described in Section~2. Subsequent queries operate on the local database and do not require an internet connection. 
The local database is stored either in the user's data directory (specified by an environment variable \texttt{OPENMAPP\_ANALYSES\_DATA}, or defaulting to \texttt{\raisebox{-0.5ex}{\textasciitilde}/.local/share/openmapp-analyses/} on Linux or \texttt{\raisebox{-0.5ex}{\textasciitilde}/Library/Application\textbackslash\ Support/openmapp-analyses/} on macOS) or a file specified by the argument \texttt{-{}-data FILE}.

The \texttt{update} command can be executed again to incorporate changes in the upstream sources.
An overview of the tools and statistical models, including the numbers of analyses and implementations, version information, and the retrieval status of each source in the most recent update, is obtained with
\begin{lstlisting}
> openmapp-analyses tools
\end{lstlisting}

\subsection{Querying the database}
\label{subsec:query-database}
The \texttt{search} command provides a flexible mechanism for selecting analyses according to different criteria. Of particular interest is the possibility of performing set operations on the analysis inventories of different tools.
For example, to identify the analyses implemented in both SModelS and CheckMATE, one uses
\begin{lstlisting}
> openmapp-analyses search --tool smodels --tool checkmate
\end{lstlisting}
Conversely, to identify analyses available in SModelS but not in CheckMATE, the appropriate query is
\begin{lstlisting}
> openmapp-analyses search --tool smodels --not-tool checkmate
\end{lstlisting}
The union of the analysis inventories of the two tools is obtained with
\begin{lstlisting}
> openmapp-analyses search --any-tool smodels --any-tool checkmate
\end{lstlisting}
Such queries are particularly useful for identifying complementary analysis coverage and opportunities for extending the databases of individual tools.

The overlap between the analysis inventory of a given tool and those of all other tools can also be determined. For instance, 
\begin{lstlisting}
> openmapp-analyses search --tool smodels --other
\end{lstlisting}
returns, for each tool, the number of analyses it has in common with SModelS.
Queries can furthermore be based on bibliographic metadata. As an example,
\begin{lstlisting}
> openmapp-analyses search --where collaborations=CMS --where year=2021
\end{lstlisting}
selects CMS publications from 2021, while
\begin{lstlisting}
> openmapp-analyses search --where "title~dark matter"
\end{lstlisting}
selects publications containing the expression ``dark matter'' in their title. Metadata-based and tool-based selection criteria can be combined in a single query.

\subsection{Retrieving information on individual analyses}
\label{subsec:information-indv-analyses}
A typical use case is to determine whether a particular experimental analysis has already been implemented in a public reinterpretation tool. This can be done, for example, using the experimental analysis identifier,
\begin{lstlisting}
> openmapp-analyses search --analysis-id ATLAS-SUSY-2018-31
\end{lstlisting}
or the corresponding \arxiv identifier,
\begin{lstlisting}
> openmapp-analyses search --arxiv 1908.03122
\end{lstlisting}
For a known \inspire identifier, the \texttt{show} command provides direct access to the corresponding database entry. For example,
\begin{lstlisting}
> openmapp-analyses show 1748602 --details
\end{lstlisting}
displays the available implementations, together with their names and associated links.

\subsection{Machine-readable output and local web interface}
\label{subsec:local-web}
In addition to the human-readable terminal output, the command-line interface supports the export of query results in JSON format. For example,
\begin{lstlisting}
> openmapp-analyses search --tool smodels --json > smodels.json
\end{lstlisting}
writes the selected database entries to a JSON file for further processing. This functionality allows the OpenMAPP Analysis Summary to be integrated into scripts and automated workflows.

\noindent
Finally, the command
\begin{lstlisting}
> openmapp-analyses webpage
\end{lstlisting}
generates a local copy of the interactive web interface based on the local database. The resulting HTML file can be opened directly in a browser without the need for a web server. \\

\noindent
A complete description of the available commands and options is provided in the project documentation~\cite{AnalysisSummary}.

\section{Conclusions and outlook}
\label{sec:conclusion}
The OpenMAPP Analysis Summary provides a common entry point to the analysis inventories of public reinterpretation and analysis-preservation tools, as well as to the statistical models published for experimental analyses, addressing a long-standing need of the reinterpretation community. By building on information maintained by the individual tool developers and by \hepdata, and by automatically updating the database every night, it improves the discoverability of existing reinterpretation resources with minimal additional maintenance effort.

The infrastructure is designed to automatically accommodate further resources: any tool that publishes its analysis list in machine-readable form and is registered with \hepdata is automatically included. The OpenMAPP Analysis Summary thus represents a step towards a more interconnected ecosystem of reinterpretation resources in high-energy physics.

\section*{Acknowledgements}

We thank A.~Lessa and W.~Waltenberger for useful feedback. A.M.\ thanks A.~Lessa for his help with extracting experimental analysis identifiers from the \arxiv comments. \\

\noindent
Claude (Anthropic) was used to assist in the development of the OpenMAPP Analysis Summary tool, while ChatGPT (OpenAI) was used to help draft this article. The authors take responsibility for the software and the scientific content of the article.

\paragraph{Funding information}
This work was supported by the CHIST-ERA project OpenMAPP under grants ANR-23-CHRO-0006 and UKRI EP/Y036360/1; JSPS KAKENHI Grant Number JP26KF0233; and the IPPP National Centre Grant from STFC (UKRI4534).
M.H.\ acknowledges support as a JSPS International Research Fellow.

\appendix
\section{The analyses JSON schema}
\label{app:analyses-declaration-schema}

The analyses JSON schema~\cite{DeclarationSchema} defines a common standard for reinterpretation tools to communicate to HEPData which analyses they implement and where the implementations can be found. The format is designed to be self-descriptive, including information on the tool and its version as well as human-readable descriptions of the analyses. Standardisation facilitates the exchange and discovery of information, while extensibility is intended to accommodate future needs without frequent revisions of the standard. URL templates reduce redundancy and improve readability and maintainability. The specification below follows version 1.0.0 of the standard as documented in Ref.~\cite{DeclarationSchema}. It concerns the input inventories, rather than the combined database described in Section~\ref{sec:DatabaseConstruction}.

Similarly to the combined database, three main levels of information are distinguished:
\begin{itemize}
\item \textbf{Database level:} schema version, tool name and version, record creation date, type of information provided by the tool, URL templates, and (optionally) the licence for the implementations.
\item \textbf{Analysis level:} \inspire identifier and (optionally) signature type and human-readable analysis name.
\item \textbf{Implementation level:} implementation identifier and (optionally) a path specifier.
\end{itemize}

In the following, the exact requirements of the schema are outlined, followed by an example JSON.
An analyses JSON file can be validated against the standard using the Python package \texttt{jsonschema}~\cite{jsonschema_python}.

\paragraph{Required fields.}
The following top-level fields are mandatory (the data types are indicated in parentheses):
\begin{itemize}
\item \texttt{schema\_version} (constant): version of the analyses JSON schema applicable to the file, fixed to \texttt{1.0.0} for the present specification.
\item \texttt{tool} (string): name of the tool implementing the analyses.
\item \texttt{version} (string): version of the tool used to implement the analyses.
\item \texttt{date\_created} (string, \texttt{date-time} format): creation date of the JSON file, formatted according to Ref.~\cite{rfc3339}, e.g. \texttt{2018-11-13T20:20:39+00:00}.
\item \texttt{implementations\_description} (string): type of information provided by the tool for the analyses. This is used to describe links to the analysis implementations on HEPData and INSPIRE, e.g. \texttt{SModelS analysis}.
\item \texttt{url\_templates} (object): dictionary of URL templates for the main tool repository and other relevant pages. It must contain:
  \begin{itemize}
  \item \texttt{main\_url} (string): URL template for the main repository, typically containing a placeholder such as \verb|{name}| for the implementation name.
  \end{itemize}
\item \texttt{analyses} (array): list of analyses implemented in the tool. The array must contain at least one entry, and all entries must be unique. Each entry must contain:
  \begin{itemize}
  \item \texttt{inspire\_id} (number): \inspire identifier of the analysis.
  \item \texttt{implementations} (array): list of the various implementations of the analysis in the tool. The array must contain at least one entry, and all entries must be unique. Each implementation must contain:
    \begin{itemize}
    \item \texttt{name} (string): internal name of the implementation, used to retrieve information and to substitute URL placeholders.
    \end{itemize}
  \end{itemize}
\end{itemize}

URL placeholders are resolved using fields of the corresponding entry in the \texttt{implementations} array. These fields must not themselves reference one another. For example, the following fragments are permitted:
\begin{lstlisting}
"url_templates": {"main_url": "https://github.com/SModelS/{path}/{name}"}
"implementations": [{"name": "ANA1", "path": "13TeV/EXP1"}]
\end{lstlisting}
which resolves to \texttt{https://hepdata.net/13TeV/EXP1/ANA1}.
By contrast, the following fragments are not permitted, since the value of \texttt{path} itself references \texttt{name}:
\begin{lstlisting}
"url_templates": {"main_url": "https://github.com/SModelS/{path}"}
"implementations": [{"name": "ANA1", "path": "13TeV/EXP1/{name}"}]
\end{lstlisting}

\paragraph{Additional standardised fields.}
The following properties are defined by the standard but are optional:
\begin{itemize}
\item Within \texttt{url\_templates}:
  \begin{itemize}
  \item \texttt{val\_url} (string): URL template for the validation page, typically containing a placeholder such as \verb|{name}| for the implementation name.
  \end{itemize}
\item Within each entry of \texttt{analyses}:
  \begin{itemize}
  \item \texttt{signature\_type} (string): signature of the analysis, e.g. \texttt{prompt} or \texttt{displaced}.
  \item \texttt{pretty\_name} (string): human-readable name of the analysis.
  \item Within each entry of \texttt{implementations}:
    \begin{itemize}
    \item \texttt{path} (string): path to the implementation in the tool, which can be used to substitute URL placeholders but must not reference other fields of the implementation.
    \end{itemize}
  \end{itemize}
\item \texttt{implementations\_license} (object): top-level dictionary describing the license applicable to the analysis implementations. If omitted, the license is taken to be CC0. If provided, the dictionary must contain:
  \begin{itemize}
  \item \texttt{name} (string): name of the license, with a maximum length of 256 characters.
  \item \texttt{url} (string): URL of the license, with a maximum length of 256 characters.
  \end{itemize}
  It may additionally contain \texttt{description} (string), a description of the license. No other properties are allowed within this dictionary.
\end{itemize}

\paragraph{Additional non-standardised fields.}
Apart from the properties specified above, the standard permits an arbitrary number of additional fields, subject to the explicit restriction on the license dictionary. These additional fields are not standardised and are not checked by the schema. They allow tools to provide further information specific to their implementations without requiring an extension of the common standard.

\paragraph{Example.}
The following minimal example, taken from the documentation of the standard~\cite{DeclarationSchema}, illustrates a conforming analysis inventory:
\begin{lstlisting}
{
  "schema_version": "1.0.0",
  "tool": "SModelS",
  "version": "3.0.0",
  "date_created": "2018-11-13T20:20:39+00:00",
  "implementations_description": "SModelS analysis",
  "url_templates": {
    "main_url": "https://github.com/SModelS/smodels-database-release/tree/main/{name}"
  },
  "analyses": [
    {
      "inspire_id": 1795076,
      "implementations": [
        {
          "name": "ATLAS-EXOT-2018-48"
        }
      ]
    }
  ]
}
\end{lstlisting}
A more elaborate example is available in the HEPData repository at \href{https://github.com/HEPData/hepdata/blob/main/tests/test_data/analyses_example.json}{this URL}.





\section{The analyses summary JSON schema}
\label{app:combined-schema}

The analyses summary JSON schema~\cite{CombinedSchema} defines the structure of the combined database \texttt{analyses\_summary.json} written by \texttt{openmapp-analyses update}. It follows the JSON Schema standard~\cite{JSONSchema}. The specification below follows version 1.0.0 of the schema. 
The database can be validated against the schema using the Python package \texttt{jsonschema}~\cite{jsonschema_python}. The three levels of information it contains are described in Section~\ref{sec:DatabaseConstruction}. In the following, the required and optional fields are listed, followed by an example.

\paragraph{Required fields.}
The following top-level fields are mandatory (the data types are indicated in parentheses):
\begin{itemize}
\item \texttt{schema\_version} (string): version of the analyses summary JSON schema, \texttt{1.0.0} for the present specification.
\item \texttt{date\_created} (string): date and time of the update that created the database, formatted according to Ref.~\cite{rfc3339}, e.g.\ \texttt{2026-12-01T13:04:59+00:00}.
\item \texttt{sources} (object): one entry per tool or statistical model, with its name as key. Each entry must contain:
  \begin{itemize}
  \item \texttt{source\_url} (string): address from which the list of analyses was read.
  \item \texttt{status} (string): \texttt{ok} if the source was read in the last update, \texttt{kept} if it could not be read and the data of an earlier update are kept, or \texttt{error} if it could not be read and no earlier data exist.
  \end{itemize}
\item \texttt{analyses} (array): one entry per publication. Each entry must contain:
  \begin{itemize}
  \item \texttt{inspire\_id} (integer): INSPIRE identifier of the publication, used as the common key.
  \item \texttt{tools} (object): the tools and statistical models in which the analysis is available, with their names as keys; at least one entry. Each entry must contain:
    \begin{itemize}
    \item \texttt{implementations} (array): the implementations of the analysis in this tool or statistical model; at least one entry. Each implementation must contain:
      \begin{itemize}
      \item \texttt{main\_url} (string): link to the implementation, beginning with \texttt{http://} or \texttt{https://}.
      \end{itemize}
    \end{itemize}
  \end{itemize}
\end{itemize}

\paragraph{Additional standardised fields.}
The following properties are defined by the schema but are optional:
\begin{itemize}
\item \texttt{tool\_list} (object): where the list of tools used in the update was taken from. It must contain \texttt{origin} (string), which is \texttt{hepdata} for HEPData's list of tools~\cite{HEPDataEndpoints}, \texttt{hepdata-saved} for a copy saved by an earlier update, \texttt{packaged} for the list included in the package, or \texttt{file} for a file given by the user. It may also contain \texttt{location} (string), the address or file used, \texttt{retrieved} (string or null), the time the list was retrieved, and \texttt{error} (string), why HEPData's list of tools could not be read.
\item \texttt{inspire\_status} (object): the result of the INSPIRE lookup in the update. It must contain \texttt{status} (string), which is \texttt{ok} if the INSPIRE information was updated, \texttt{kept} if INSPIRE could not be reached and the earlier information is kept, or \texttt{skipped} if INSPIRE was not queried. It may also contain \texttt{n\_with\_info} (integer), the number of publications with INSPIRE information, and \texttt{error} (string).
\item Within each entry of \texttt{sources}:
  \begin{itemize}
  \item \texttt{kind} (string): \texttt{tool} or \texttt{statistical\_model}.
  \item \texttt{format} (string): the kind of list, \texttt{analyses\_schema} for a list following the analyses JSON schema (Appendix~\ref{app:analyses-declaration-schema}), \texttt{hepdata\_legacy} for the older HEPData format without a schema, or \texttt{hepdata\_search} for HEPData search results.
  \item \texttt{schema\_version} (string or null): for \texttt{analyses\_schema}, the version of the analyses JSON schema given in the tool's file, e.g.\ \texttt{1.0.0}; null otherwise.
  \item \texttt{tool\_name\_in\_file}, \texttt{version}, \texttt{date\_created} (string or null): the tool's name, its version and the creation date of its list, as given in its file.
  \item \texttt{n\_analyses}, \texttt{n\_implementations} (integer): numbers of analyses and implementations.
  \item \texttt{kept\_from} (string or null): for status \texttt{kept}, the date of the update the data come from.
  \item \texttt{error} (string): why the source could not be read.
  \end{itemize}
\item Within each entry of \texttt{analyses}:
  \begin{itemize}
  \item \texttt{inspire} (object): information about the publication from INSPIRE, the same for all tools: \texttt{arXiv\_id} (string), \texttt{title} (string), \texttt{collaborations} (array of strings), \texttt{year} (integer), \texttt{report\_numbers} (array of strings), \texttt{dois} (array of strings) and \texttt{analysis\_ids} (array of strings), the experimental analysis identifiers.
  \item Within each entry of \texttt{tools}:
    \begin{itemize}
    \item \texttt{analysis\_info} (object): additional information about the analysis given by the tool, e.g.\ its own analysis identifier.
    \item Within each entry of \texttt{implementations}:
      \begin{itemize}
      \item \texttt{name} (string) and \texttt{path} (string): the implementation's name and path, as given by the tool.
      \item \texttt{val\_url} (string): link to the validation material, beginning with \texttt{http://} or \texttt{https://}.
      \item \texttt{raw\_value} (string): for lists in the older HEPData format, the value as given in the file.
      \end{itemize}
    \end{itemize}
  \end{itemize}
\end{itemize}

\paragraph{Additional non-standardised fields.}
No other fields are allowed, with two exceptions: \texttt{analysis\_info} and each implementation may contain any further fields given by the tool, which are kept unchanged. The links \texttt{main\_url} and \texttt{val\_url} are built from the tool's URL templates and the fields of each implementation. The information in the combined database is therefore as detailed as each tool's own list: for the analysis in the example below, SModelS provides a path, a validation link and additional analysis information, whereas SimpleAnalysis provides only a name and a link.

\paragraph{Example.}
The following shortened example shows the structure of \texttt{analyses\_summary.json} for one analysis; ``\dots'' marks omitted content.
\begin{lstlisting}[basicstyle=\footnotesize\ttfamily]
{
  "schema_version": "1.0.0",
  "date_created": "2026-12-01T13:04:59+00:00",
  "tool_list": {"origin": "hepdata", ...},
  "inspire_status": {"status": "ok", ...},
  "sources": {
    "SModelS": {"kind": "tool", "format": "analyses_schema", "schema_version": "1.0.0",
                "version": "3.1.0+superseded", "status": "ok", "n_analyses": 116, ...},
    "HS3": {"kind": "statistical_model", "format": "hepdata_search",
            "status": "ok", ...},
    ...
  },
  "analyses": [
    {
      "inspire_id": 1748602,
      "inspire": {
        "arXiv_id": "1908.03122",
        "title": "Search for bottom-squark pair production with the ATLAS detector...",
        "collaborations": ["ATLAS"],
        "year": 2019,
        "report_numbers": ["CERN-EP-2019-142"],
        "dois": ["10.1007/JHEP12(2019)060"],
        "analysis_ids": ["ATLAS-SUSY-2018-31"]
      },
      "tools": {
        "SModelS": {
          "analysis_info": {"ana_id": "ATLAS-SUSY-2018-31", ...},
          "implementations": [
            {
              "name": "ATLAS-SUSY-2018-31_ul",
              "path": "13TeV/ATLAS/ATLAS-SUSY-2018-31/",
              "main_url": "https://github.com/SModelS/smodels-database-release/tree/main/13TeV/...",
              "val_url": "https://smodels.github.io/docs/Validation#ATLAS-SUSY-2018-31_ul",
              ...
            },
            {"name": "ATLAS-SUSY-2018-31_em", ...}
          ]
        },
        "SimpleAnalysis": {
          "implementations": [
            {
              "name": "ANA-SUSY-2018-31",
              "main_url": "https://gitlab.cern.ch/atlas-sa/simple-analysis/.../ANA-SUSY-2018-31.cxx"
            }
          ]
        },
        "CheckMATE": {...}, "HistFactory": {...}, "MadAnalysis": {...}
      }
    },
    ...
  ]
}
\end{lstlisting}


\bibliographystyle{unsrturl}
\bibliography{openmapp-webpage-ref}
\end{document}